\documentclass[
  aps,
  prd,
  twocolumn,
  superscriptaddress,
  nofootinbib,
  amsmath,
  amssymb,
  floatfix
]{revtex4-2}

\usepackage{graphicx}
\usepackage{booktabs}
\usepackage{bm}
\usepackage{ulem}
\usepackage[colorlinks=true,linkcolor=blue,citecolor=blue,urlcolor=blue]{hyperref}

\newcommand{\be}{\begin{equation}}
\newcommand{\ee}{\end{equation}}

\begin{document}

\title{Phase selection and the trace anomaly in color-superconducting quark stars within an RG-consistent NJL model}

\author{Wen-Jie Xie}
\email{xiewenjie@ycu.edu.cn}
\affiliation{Department of Energy Engineering, Yuncheng University, Yuncheng 044000, China}
\affiliation{Shanxi Province Intelligent Optoelectronic Sensing Application Technology Innovation Center, Yuncheng University, Yuncheng 044000, China}
\author{Cheng-Jun Xia}
\email{cjxia@yzu.edu.cn}
\affiliation{Center for Gravitation and Cosmology, College of Physical Science and Technology, Yangzhou University, Yangzhou 225009, China}

\date{\today}

\begin{abstract}
The effect of competition between color-superconducting phases on the trace anomaly of quark matter in compact stars is examined. Three-flavor matter in bare quark stars is described by a renormalization-group-consistent Nambu--Jona-Lasinio model, with the stellar surface defined by vanishing pressure at finite density. Relative weights are assigned to points on a grid of vector and diquark coupling ratios using multimessenger observations, subject to the requirement $M_{\max}>2\,M_\odot$.
From the tabulated models, 43 pairs are identified with similar radii and tidal deformabilities at $1.4\,M_\odot$ and similar maximum masses. The normalized trace anomaly at $\epsilon=600~{\rm MeV\,fm^{-3}}$ is denoted by $\Delta_{600}$. The largest absolute difference in $\Delta_{600}$ within a matched pair is 0.1173 on the tabulated branches. For this pair, the transition between the two-flavor color-superconducting and color-flavor-locked phases is reconstructed using a Maxwell construction. The difference is reduced to 0.0058, and both reconstructed maximum masses fall below $2\,M_\odot$. On the original grid, the weighted median of $\Delta_{600}$ is 0.0996, with a central 68\% interval of $[0.0775,0.1157]$. Four grid points whose reconstructed maximum masses fall below the threshold are then excluded. With the tabulated branches and relative weights retained for the remaining points, the 84th percentile of the energy density at which $\Delta$ first reaches zero rises from 2029 to $2197~{\rm MeV\,fm^{-3}}$. Thus, the trace-anomaly difference and the mass classification of the matched pair are both affected by phase reconstruction, while the median and central 68\% interval of $\Delta_{600}$ are preserved at the quoted precision when the four points are excluded.
\end{abstract}

\maketitle

\section{Introduction}

The dense-matter equation of state (EOS) is constrained by compact-star mass--radius relations, maximum masses, and tidal deformabilities. The pressure--energy-density relation is inferred from these observables within an assumed EOS framework. Hadronic stars, hybrid stars, and quark-matter configurations can occupy overlapping regions of the mass--radius plane, leaving a degeneracy in the microscopic composition \cite{Baym2018_RPP81-056902,Annala2022_PRX12-011058,Annala2023_NC14-8451,Marczenko2024_PRD109-L041302,Mariani2024_PRD109-063022,Mariani2024PRD110043026,Legred2025_PRD112-063003,Dong2025_PRD112-063043,Huang2024_MNRAS529-4650}.

Complementary information about the bulk thermodynamics is provided by the normalized trace anomaly,
\be
\Delta(\epsilon)=\frac{\epsilon-3P}{3\epsilon}
=\frac{1}{3}-\frac{P}{\epsilon},
\label{eq:delta_def}
\ee
where $P$ and $\epsilon$ denote the pressure and energy density. Its use as a diagnostic of conformality in neutron-star matter was proposed by Fujimoto et al.~\cite{Fujimoto2022_PRL129-252702,Fujimoto2023_PRL130-91404}. In the scale-invariant limit, $P=\epsilon/3$ and $\Delta=0$. Departures from this relation are generated by explicit quark masses and the quantum breaking of scale invariance~\cite{Borsanyi2018_JHEP2018-205}. Relations among $\Delta$, the speed of sound, and neutron-star observables have been studied in parametric and nonparametric EOS reconstructions \cite{Cai2023_PRD108-103041,Cai2023_ApJ952-147,Ren2026_traceprofile,Li2024_PRD110-103040,Huang2026_nonparametric_crossover}. In the scaled stellar-structure analyses by Cai et al., the central speed of sound and trace anomaly were related to compactness \cite{Cai2023_PRD108-103041,Cai2023_ApJ952-147}. Along smooth cold-matter EOS segments, local stiffness is characterized by $c_s^2=dP/d\epsilon$, and $\Delta$ is determined by the bulk ratio $P/\epsilon$. Trace-anomaly information inferred from heavy-ion collective flow has also been compared with neutron-star reconstructions \cite{Li2026_traceflow}. A negative $\Delta$ corresponds to $P/\epsilon>1/3$. Causal sound propagation is governed by $c_s^2\leq1$.

Within the present analysis, the trace-anomaly comparison is performed with equations of state for color-superconducting quark matter generated by a renormalization-group-consistent Nambu--Jona-Lasinio (NJL) model. The NJL model is an effective framework in which dynamical chiral symmetry breaking, vector repulsion, and diquark pairing are treated within a common mean-field setup \cite{Nambu1961_PR122-345,Buball2005_PR407-205,Alford2008_RMP80-1455,Xia2024_PRD110-014022,Cao2025_PLB860-139140}. At neutron-star densities, RG consistency is imposed to reduce regulator dependence and cutoff artifacts in the treatment of color-superconducting condensates \cite{Gholami2025_PRD111-014006,Gholami2025_PRD111-103034,Tang2026_RGNJL_PNJL,MUSES_NJL_module}. The choice of this framework is further motivated by recent EOS analyses in which astrophysical observations were shown to constrain the color-superconducting gap, a quantity that affects quark-matter stiffness \cite{Kurkela2024_PRL132-262701}. A direct-grid score weighting is used to connect the microscopic competition between vector repulsion and diquark pairing to the bulk trace anomaly and to test which features remain after compact-star selection.

The dependence of $\Delta(\epsilon)$ on microscopic modeling has been examined in substantially different quark-matter constructions. Across these constructions, changes in vector dynamics, pairing, high-density matching, and strong first-order transitions have been found to modify $\Delta(\epsilon)$ in perturbative quantum chromodynamics (pQCD) quark-star calculations, density-dependent NJL-to-pQCD constructions, confining density-functional models, paired 2SC analyses, CFL quark-star sequences, and twin-star scenarios \cite{Jimenez2019_PRD100-114041,Pinto2023_PRC107-045807,Ivanytskyi2022_Particles5-514,Fukushima2025_PRD111-094006,Oikonomou:2023otn,Jimenez2024_PRD110-114014}. Within selected NJL-based hybrid-star and alternative quark-star model classes, Bayesian constraints on microscopic quark-matter parameters and deconfinement indicators have been reported \cite{Albino2024PRD110083037,Issifu2024_strongQM}. In medium-separation-scheme NJL studies and hybrid or crossover Bayesian analyses, shifts in the inferred trace-anomaly and sound-speed profiles have been found when regularization prescriptions or high-density matching assumptions are changed \cite{Lopes2025_MSSpeak,Azeredo2026_MSS,Geng2026_CrossoverEOS,Ayriyan2025_BayesianQuarkMatter}. In nuclear-to-quark continuity models, quark degrees of freedom can emerge through a smooth crossover without requiring a separate quark branch at finite density and zero pressure \cite{Kojo2021_PRD104-63036,McLerran2019_PRL122-122701}.

In the Bayesian analysis by Xie et al., quark stars with a finite-density zero-pressure surface were studied using an interacting MIT bag model with perturbative QCD corrections. The roles of effective bag parameters, stiffness, color superconductivity, and prior assumptions in multimessenger inference were examined \cite{Xie2026_PRD114-023016}. In the RG-consistent NJL model, chiral condensates and pairing gaps are determined self-consistently. The effects of pairing and vector repulsion on stellar sequences have been studied in this framework \cite{Gholami2025_PRD111-103034}. Here, the corresponding trace-anomaly predictions are weighted on the grid of vector and diquark coupling ratios. These weights are conditional on the adopted model, grid prior, multimessenger score, and surface prescription. The parameters and weights therefore have a different interpretation from those of the bag-model analysis. In a broader parameterization allowing a smooth hadron--quark crossover, comparatively weak astrophysical constraints were found for high-density quark-matter parameters \cite{Grundler2026_PRD113-103012}.

The dependence of $\Delta(\epsilon)$ on the vector and diquark coupling ratios is examined over $150$--$900~{\rm MeV\,fm^{-3}}$. The score-weighted predictions are compared with the neutron-star reconstruction of Fujimoto et al. and with the heavy-ion results compiled by Li over their respective ranges of coverage \cite{Fujimoto2022_PRL129-252702,Li2026_traceflow}. To test whether models with similar stellar properties can yield different trace anomalies, pairs are matched in radius and tidal deformability at $1.4\,M_\odot$ and in maximum mass. For the pair with the largest tabulated difference in $\Delta_{600}$, the transition between the two-flavor color-superconducting (2SC) and color-flavor-locked (CFL) phases is reconstructed. The difference is then reevaluated, and each reconstructed sequence is tested against the original requirement $M_{\max}>2\,M_\odot$.

The model, multimessenger score, and trace-anomaly diagnostics are described in Sec.~\ref{sec:framework}. The weighted trace-anomaly band, the correlation between the vector and diquark couplings, and the matched-model reconstruction are presented in Sec.~\ref{sec:results}, together with the stellar predictions and robustness tests. The conclusions are summarized in Sec.~\ref{sec:conclusion}.

\section{Model and score-weighted inference}
\label{sec:framework}

\subsection{Quark-matter model and stellar structure}

Bare quark stars are modeled with the public MUSES implementation of the RG-consistent three-flavor NJL model \cite{Gholami2025_PRD111-014006,Gholami2025_PRD111-103034,MUSES_NJL_module}. The quark-matter EOS is continued to a finite-density surface at $P=0$ as specified in Sec.~\ref{sec:surface_selection}. The stellar sequences contain neither a hadronic mantle nor a nuclear crust.

The scalar and pseudoscalar, vector, diquark, and axial-anomaly interactions are described by
\be
\begin{aligned}
{\cal L}_{\rm int}={}&
G_S\sum_{a=0}^{8}\left[
(\bar q\tau_a q)^2+(\bar q i\gamma_5\tau_a q)^2\right]
-G_V(\bar q\gamma^\mu q)^2  \\
&+G_D\sum_{A,A'=2,5,7}
(\bar q i\gamma_5\tau_A\lambda_{A'} C\bar q^T)
(q^T C i\gamma_5\tau_A\lambda_{A'}q)  \\
&-K\left[\mathrm{det}_f\!\left(\bar q(1+\gamma_5)q\right)+
\mathrm{det}_f\!\left(\bar q(1-\gamma_5)q\right)\right],
\end{aligned}
\label{eq:njl_int}
\ee
where $\tau_a$ and $\lambda_a$ act in flavor and color space, $C$ is the charge-conjugation matrix, and $\mathrm{det}_f$ denotes the flavor determinant of the three-flavor matrix built from $\bar q(1\pm\gamma_5)q$. The RKH vacuum parameter set is adopted, with the three-momentum cutoff $\Lambda' = 602.3$ MeV, quark current masses $m_{u0}=m_{d0}=5.5$ MeV and $m_{s0}=140.7$ MeV, four-point coupling $G_S = 1.835/{\Lambda'}^2$, and six-point coupling $K = 12.36/{\Lambda'}^5$~\cite{Rehberg1996_PRC53-410}. This parameter set gives $m_\pi=135.0$ MeV, $m_K=497.7$ MeV, $m_{\eta'}=957.8$ MeV, $m_{\eta}=514.0$ MeV, and $f_\pi=92.4$ MeV~\cite{Rehberg1996_PRC53-410}. The corresponding vacuum quark condensates are $\langle\bar{u}u\rangle=\langle\bar{d}d\rangle=-1.843\ \mathrm{fm}^{-3}$ and $\langle\bar{s}s\rangle=-2.227\ \mathrm{fm}^{-3}$. These values correspond to constituent quark masses $M_u=M_d=367.6\ \mathrm{MeV}$ and $M_s=549.5\ \mathrm{MeV}$. The vector and diquark couplings are varied across the grid but are held fixed for each EOS table through the dimensionless ratios
\be
\eta_V=\frac{G_V}{G_S},\qquad
\eta_D=\frac{G_D}{G_S}.
\label{eq:eta_def}
\ee

The vector interaction is repulsive and generally stiffens the EOS. With the flavor-singlet vector current in Eq.~\eqref{eq:njl_int}, the common quark chemical potential is shifted to $\tilde\mu=\mu-2G_V n_q$, where $n_q$ is the total quark number density. The diquark coupling sets the pairing strength and affects the competition between the 2SC and CFL phases. Along each EOS, density dependence enters through the mean fields, the neutrality conditions, and the selected phase. Holding the couplings fixed eliminates rearrangement terms associated with explicitly density-dependent couplings, such as the vector coupling used in the NJL-to-pQCD construction of Ref.~\cite{Pinto2023_PRC107-045807}. The native MUSES RG prescription is used with an ultraviolet scale $\Lambda\gg\Lambda'$ to reduce regulator artifacts at high density.

Electric and color neutrality are imposed together with $\beta$ equilibrium. The chiral, 2SC, and CFL branches are examined by solving for the constituent masses, pairing gaps $\Delta_1,\Delta_2,\Delta_3$, and neutrality chemical potentials self-consistently. Changes in pairing strength can shift the onset of a paired phase and modify the pressure and trace anomaly in a density-dependent manner \cite{Fukushima2025_PRD111-094006}. For each calculated EOS, the stellar structure and tidal equations are solved to obtain $M_{\max}$, $R(M)$, and the tidal deformability $\Lambda(M)$.

\subsection{Coupling grid and multimessenger scores}

Only the vector and diquark coupling ratios are scanned. The scalar and axial-anomaly couplings and the current quark masses are fixed to the vacuum values specified above. A uniform prior is adopted over the broad scan,
\be
0\leq\eta_V\leq1.00,\qquad
0.80\leq\eta_D\leq2.00,
\ee
and the final summaries are evaluated on a locally refined grid over $0.10\leq\eta_V\leq0.60$ and $1.44\leq\eta_D\leq1.80$, with spacings $\Delta\eta_V=0.0125$ and $\Delta\eta_D=0.01$. Completed cells have equal prior weight. The final weight table contains 553 distinct coupling pairs, of which 485 have positive weight and 68 have zero weight. Scores are missing for 19 cells in the earlier parameter scan, and their contribution is unknown. The broader scan recovers the main ridge, with a few comparably scored points near the low-$\eta_V$ boundary that do not form a continuous second ridge.

Mass--radius scores are constructed from public Neutron Star Interior Composition Explorer (NICER) posteriors for PSR J0030+0451 \cite{Riley2019_ApJ887-L21}, PSR J0437--4715 \cite{Choudhury2024_ApJ971-L20}, and PSR J0740+6620 \cite{Riley2021_ApJ918-L27}. The gravitational-wave score is based on the low-spin GW170817 tidal posterior \cite{Abbott2018}. For these data $d$, the normalized grid weights are defined by
\be
p(\eta_V,\eta_D|d)\propto
{\cal L}_{\rm MR}{\cal L}_{\rm GW}{\cal L}_{M_{\max}}\,
{\cal L}_{\rm surf}\,
\pi(\eta_V,\eta_D),
\label{eq:posterior}
\ee
where $\pi$ is the grid prior and the mass and surface factors implement the selections described in Sec.~\ref{sec:surface_selection}. The weights are evaluated directly on the calculated grid because interpolation errors are appreciable near phase boundaries and excluded regions. Equation~\eqref{eq:posterior} gives relative weights conditional on the adopted scores and selections. The public posteriors retain the priors and analysis choices of the source analyses. An event-level likelihood, source-mass priors, and a selection function would be needed for a joint generative analysis.

For each source $i$, a two-dimensional kernel density estimate (KDE) $p_i(M,R)$ is evaluated along the predicted stellar sequence. The reference mass--radius score is
\be
{\cal L}_{\rm MR}=\prod_i
\exp\left\langle \ln p_i\left[M,R(M)\right]\right\rangle_{M,i},
\ee
where the average for each source is taken uniformly in mass over the intersection of the stable sequence and the central 99\% of the source's mass samples,
\be
 I_i=\left[\max(M_{\rm min},M_{i,0.5}),\,\min(M_{\rm max},M_{i,99.5})\right],
\ee
with $M_{i,0.5}$ and $M_{i,99.5}$ the corresponding mass percentiles. The KDE is sampled at 160 equally spaced masses in $I_i$. The reference geometric mean and the profile and mass-marginalized alternatives are defined by
\be
\begin{aligned}
 \ell_i^{\rm geo}&=\frac{1}{|I_i|}\int_{I_i}\!dM\,\ln p_i[M,R(M)],\\
 \ell_i^{\rm prof}&=\ln\!\left\{\max_{M\in I_i}p_i[M,R(M)]\right\},\\
 L_i^{\rm marg}&=\frac{1}{|I_i|}\int_{I_i}\!dM\,p_i[M,R(M)].
\end{aligned}
\ee
The three log scores are obtained by summing $\ell_i^{\rm geo}$, $\ell_i^{\rm prof}$, or $\ln L_i^{\rm marg}$ over sources, respectively. The geometric mean rewards agreement across the mass interval. The profile uses the best-fitting mass, and the marginalized score averages the density itself. The uniform mass measure is an averaging convention. Source-mass priors already present in the public samples are retained without further reweighting. For the tidal score, the low-spin posterior in $(q,\Lambda_1,\Lambda_2)$ is evaluated along the model prediction and marginalized over the allowed mass ratio $q$ at fixed chirp mass. The geometric-mean mass--radius score is used for the reference distribution. The alternatives are compared in Table~\ref{tab:robustness}.

\subsection{Maximum-mass and surface selection}
\label{sec:surface_selection}

The reference distribution is restricted to sequences with $M_{\max}>2\,M_\odot$ by setting the maximum-mass factor to unity for accepted sequences and zero otherwise. No additional Gaussian mass factor is applied. Since the mass information for PSR J0740+6620 already enters the NICER score, the effect of this existence requirement is assessed by comparing the grid weights before and after the cut.

For the reference surface selection, the lowest-density reference values of $\epsilon$ and $P$ are first subtracted from the MUSES table. Points with $n_B<10^{-4}~{\rm fm}^{-3}$ are removed, and the first retained positive-pressure segment is extrapolated linearly to $P=0$. A positive extrapolated baryon density and a shifted surface proxy $\epsilon(P=0)/n_B(P=0)<930~{\rm MeV}$ are required. This prescription defines the surface used in the stellar calculation.

For neutral matter in equilibrium at zero temperature, the identity $\epsilon+P=\mu_B n_B$ reduces to $\epsilon/n_B=\mu_B$ at the finite-density surface where $P=0$. In the shifted tables the extrapolated proxy and $\mu_B(P=0)$ differ by 1.5--8.6 MeV at the three representative points in Table~\ref{tab:surfaceaudit}. Thermodynamic consistency after subtraction remains to be established. A separate selection using $\mu_B(P=0)<930~{\rm MeV}$ tests sensitivity to the surface prescription. Establishing absolute stability in the Bodmer--Witten sense would require consistent vacuum normalization and comparison with competing phases \cite{Gholami2025_PRD111-103034}. In particular, the 2SC solutions are computed in a three-flavor model. At three representative points the near-zero-$\Omega$ solutions have $|n_s|/(|n_u|+|n_d|+|n_s|)\lesssim7.5\times10^{-4}$. This small strange fraction alone cannot establish the stability of two-flavor matter.

The uniform rectangular prior factorizes in $\eta_V$ and $\eta_D$. With NICER and GW scores alone the weighted correlation is already $\rho_{\eta_V\eta_D}\simeq-0.63$. Applying the maximum-mass cut shifts the marginal medians from $(0.325,1.59)$ to $(0.300,1.59)$. After the shifted surface selection, the reference values are $\rho_{\eta_V\eta_D}\simeq-0.70$ and $(\eta_V,\eta_D)_{\rm med}\simeq(0.300,1.61)$. Sensitivity to the low-density cutoff and the alternate surface criterion is reported in Table~\ref{tab:robustness}.

\subsection{Trace-anomaly and sound-speed diagnostics}
\label{sec:trace_diagnostics}

Along each tabulated EOS the squared sound speed and normalized trace anomaly are evaluated as
\be
c_s^2=\frac{dP}{d\epsilon}, \qquad
\Delta(\epsilon)=\frac{1}{3}-\frac{P}{\epsilon}.
\ee
The derivative is evaluated by finite differences without spline smoothing. A resolved constant-pressure Maxwell plateau has $c_s^2=0$ in its interior. Spikes at unresolved branch switches are treated as numerical diagnostics. The reference weights and bands retain the tabulated phase assignments. Maxwell reconstructions at selected points are examined separately in Table~\ref{tab:matchedcounterfactual}. On smooth segments,
\be
\frac{d\Delta}{d\epsilon}
=-\frac{1}{\epsilon}\left(c_s^2-\frac{P}{\epsilon}\right).
\label{eq:delta_slope}
\ee
At positive energy density, $\Delta$ decreases wherever the local stiffness $c_s^2$ exceeds the bulk ratio $P/\epsilon$.

At each fixed energy density the score-weighted quantiles are evaluated from the EOS tables covering that density, without extrapolation. The diagnostics at 300, 600, and $900~{\rm MeV\,fm^{-3}}$ sample the comparison window. Here $\Delta_{600}$ denotes the value at $600~{\rm MeV\,fm^{-3}}$. For comparison with the neutron-star reconstructions and heavy-ion benchmarks compiled by Li \cite{Li2026_traceflow}, energy density is expressed in units of $\epsilon_0=150~{\rm MeV\,fm^{-3}}$. The window $1\leq\epsilon/\epsilon_0\leq6$ thus corresponds to $150$--$900~{\rm MeV\,fm^{-3}}$. These benchmarks are used only for comparison.

For each EOS the first-crossing density $\epsilon_{\Delta=0}$ is determined by following the tabulated branch in order of increasing energy density and locating the first zero of $\Delta$ by linear interpolation between adjacent entries. A crossing is found within the tabulated range for every positive-weight EOS in the final grid. Quantiles of $\epsilon_{\Delta=0}$ are computed from these individual crossings. A crossing on an EOS table can lie above the central energy density of its maximum-mass stable star.

\section{Results and discussion}
\label{sec:results}

\subsection{Score-weighted trace-anomaly band}

\begin{figure*}[t]
  \centering
  \includegraphics[width=0.86\textwidth]{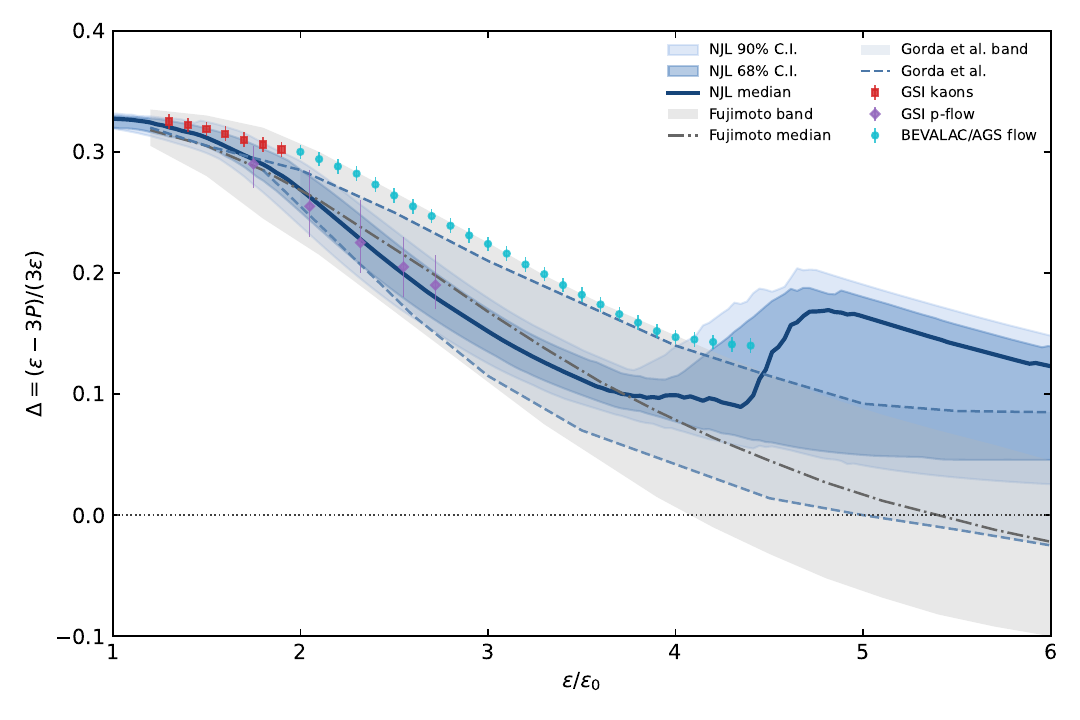}
  \caption{
  Normalized trace anomaly $\Delta$ as a function of $\epsilon/\epsilon_0$, with $\epsilon_0=150~{\rm MeV\,fm^{-3}}$. The solid blue line is the pointwise median for the original NJL grid with the mass and surface selections of Sec.~\ref{sec:surface_selection}. The dark and light blue bands enclose the central 68\% and 90\% of the score weight at each energy density. The gray band and dash-dotted line show the Fujimoto et al. reconstruction and its median \cite{Fujimoto2022_PRL129-252702}. The dashed lines bound the Gorda et al. band. Red squares, purple diamonds, and cyan circles denote the GSI kaon, GSI proton-flow, and BEVALAC/AGS flow results, respectively. The reconstructions and heavy-ion points were digitized from Li's compilation for comparison \cite{Li2026_traceflow}. The horizontal dotted line marks $\Delta=0$ ($P/\epsilon=1/3$).}
  \label{fig:benchmark}
\end{figure*}

With the original phase assignments, the NJL median and its central 68\% band remain positive throughout the energy-density range shown in Fig.~\ref{fig:benchmark}. At $\epsilon=600~{\rm MeV\,fm^{-3}}$, the weighted median of the individual EOS values of $\Delta_{600}$ is 0.0996, with a central 68\% interval of $[0.0775,0.1157]$ (Table~\ref{tab:gridquantiles}). The first zero of $\Delta$ is determined separately along each EOS as described in Sec.~\ref{sec:trace_diagnostics}. The weighted median first-crossing density is $1777~{\rm MeV\,fm^{-3}}$, with a central 68\% interval of $[1575,2029]~{\rm MeV\,fm^{-3}}$. Only $2.2\times10^{-8}$ of the normalized grid weight is carried by EOSs with a first crossing below $900~{\rm MeV\,fm^{-3}}$.

At $600~{\rm MeV\,fm^{-3}}$, the central NJL 68\% interval lies within the digitized Fujimoto band (approximately $[0.007,0.148]$). The heavy-ion points extend to about $4.4\epsilon_0$ ($660~{\rm MeV\,fm^{-3}}$). At 720 and $900~{\rm MeV\,fm^{-3}}$, the plotted NJL medians are approximately 0.169 and 0.123, above the corresponding upper edges of the Fujimoto band (0.098 and 0.045). At $900~{\rm MeV\,fm^{-3}}$, the NJL 90\% band still overlaps the Fujimoto band over the approximate interval $[0.026,0.045]$.

\subsection{Score-weighted ridge in the vector-diquark plane}

\begin{figure*}[t]
  \centering
  \includegraphics[width=0.62\textwidth]{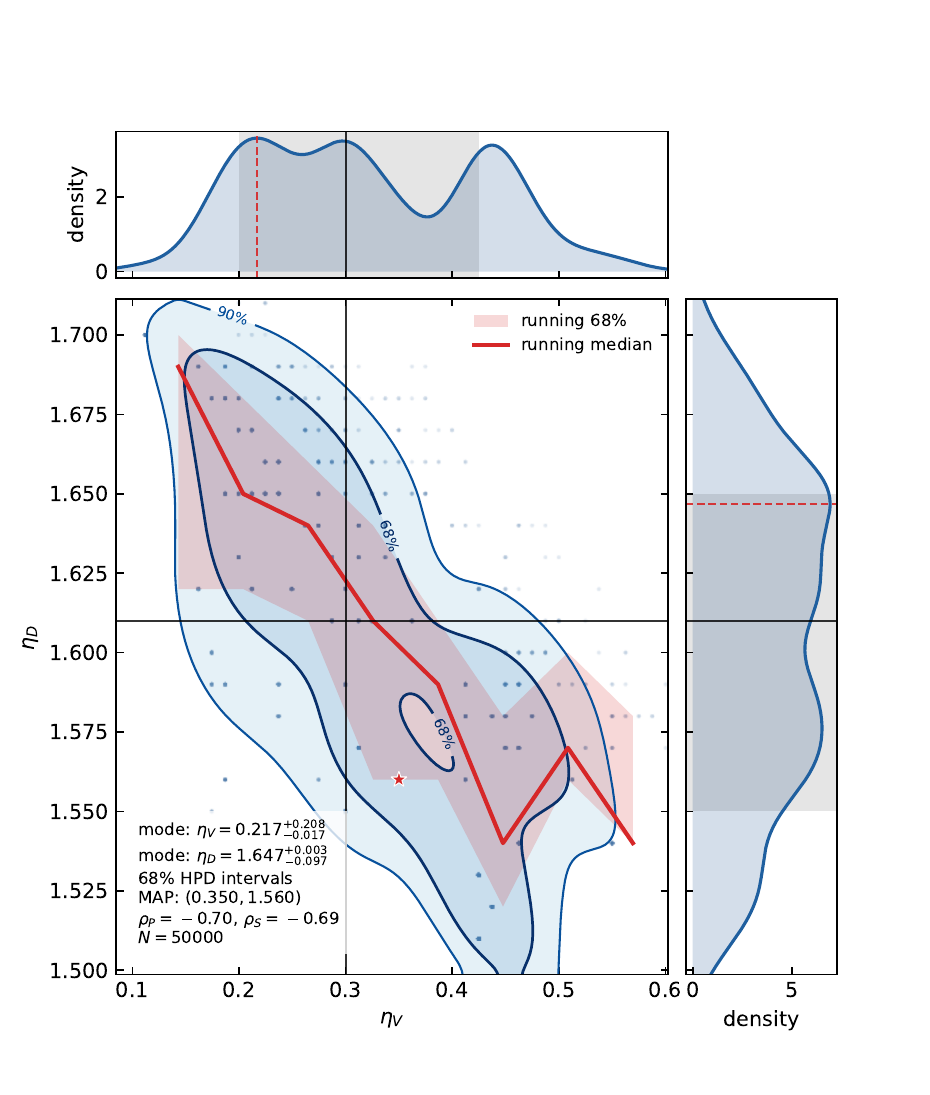}
  \caption{
  Distribution of the vector and diquark coupling ratios under the reference score and the mass and surface selections of Sec.~\ref{sec:surface_selection}. The blue contours enclose 68\% and 90\% of the smoothed joint distribution estimated from 50\,000 draws from the weighted EOS grid. The red line and pink band show the running median and central 68\% interval of $\eta_D$ as functions of $\eta_V$. The top and right panels show the marginal densities. Black lines mark the marginal medians, red dashed lines the marginal modes, and gray shading the marginal 68\% highest-density intervals. The star marks the highest-score grid point (MAP).}
  \label{fig:corner}
\end{figure*}

Larger vector couplings are preferentially associated with smaller diquark couplings in Fig.~\ref{fig:corner}. On the original weighted grid, the Pearson correlation is $-0.699$, and the dispersion along the major principal axis is 3.33 times that along the minor axis. A weighted least-squares fit of $\eta_D$ on $\eta_V$ gives
\be
\eta_D \simeq 1.71 - 0.33\,\eta_V .
\ee
This fit describes the overall trend across the selected models. The red curve in Fig.~\ref{fig:corner} shows how the median varies locally along the ridge.

The marginal medians and central 68\% intervals evaluated directly on the grid are 0.300 and $[0.2125,0.4375]$ for $\eta_V$, and 1.610 and $[1.55,1.65]$ for $\eta_D$ (Table~\ref{tab:gridquantiles}). The modal values annotated in the figure are obtained from the smoothed marginal densities. The joint score is highest at $(\eta_V,\eta_D)=(0.35,1.56)$. In the finite resample used for the figure, the 84th percentile of $\eta_D$ is 1.66.

In earlier quark-matter calculations, the trace anomaly was evaluated for specified microscopic interactions \cite{Jimenez2019_PRD100-114041,Pinto2023_PRC107-045807,Ivanytskyi2022_Particles5-514,Fukushima2025_PRD111-094006}. Here the relative weights of the coupling pairs are determined from stellar predictions within the adopted RG-NJL model. Vector repulsion and diquark pairing affect the pressure through different mechanisms \cite{Gholami2025_PRD111-103034}, and vector interactions have also been found to support massive stars in NJL-based hybrid-star analyses \cite{Albino2024PRD110083037}. The slope of the ridge describes how the two coupling ratios covary under the adopted score. To test the implications for the trace anomaly, models are matched separately in $R_{1.4}$, $\Lambda_{1.4}$, and $M_{\max}$. For the pair with the largest tabulated difference in $\Delta_{600}$, both this difference and the maximum masses are reevaluated after phase reconstruction (Table~\ref{tab:matchedcounterfactual}).

\subsection{Representative models and reconstruction of the 2SC--CFL transition}

\begin{figure*}[t]
  \centering
  \includegraphics[width=0.98\textwidth]{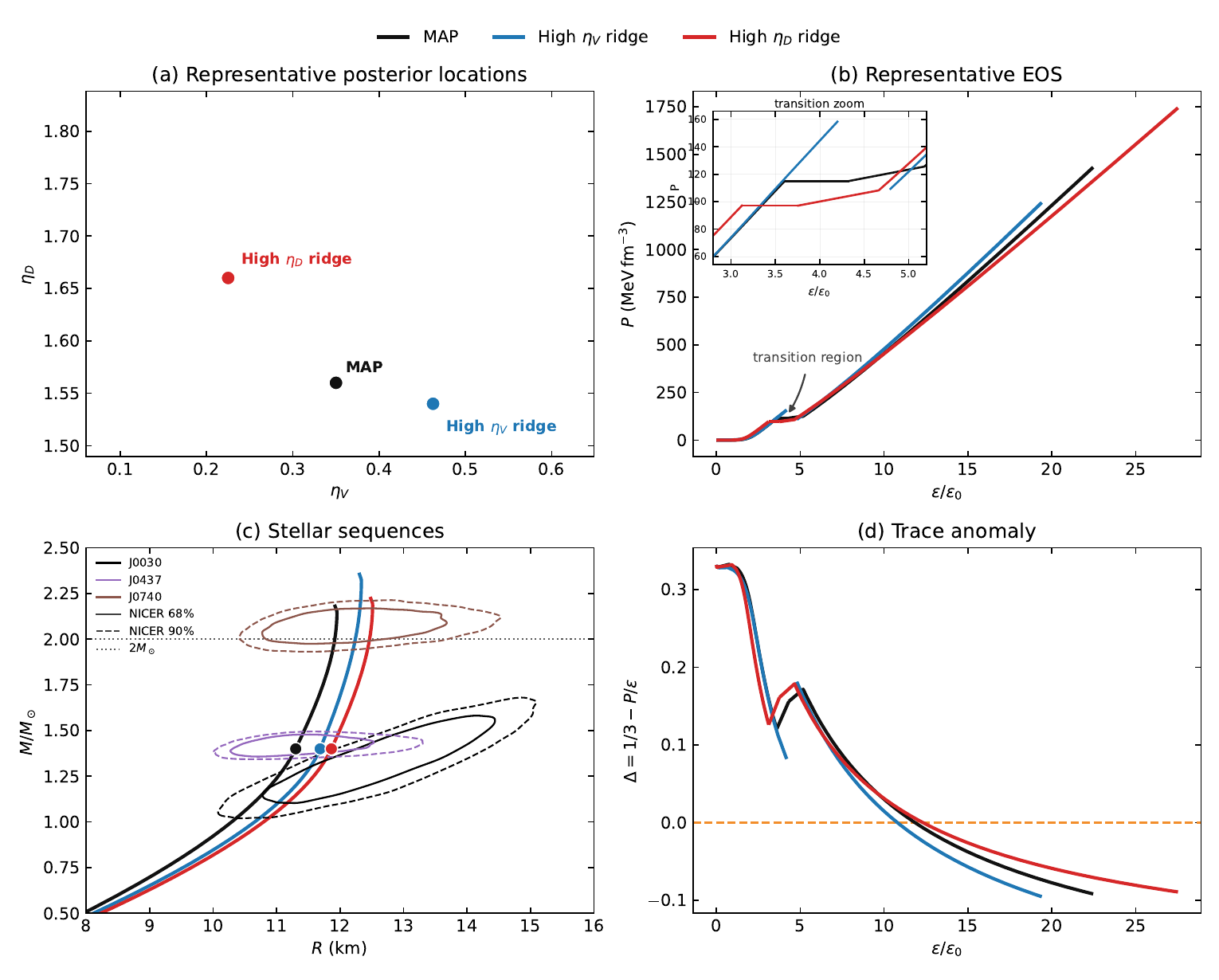}
  \caption{
  Three representative coupling pairs selected from the distribution in Fig.~\ref{fig:corner}. (a) The MAP point $(0.35,1.56)$ is shown in black, the high-$\eta_V$ point $(0.4625,1.54)$ in blue, and the high-$\eta_D$ point $(0.225,1.66)$ in red. (b) Pressure versus energy density in the native EOS reruns, with the transition region enlarged in the inset. Auxiliary Maxwell plateaus are shown for the MAP and high-$\eta_D$ cases. The high-$\eta_V$ curve is left open across the unresolved crossing. (c) Mass--radius sequences for these coupling pairs, with markers at $1.4\,M_\odot$ and a dotted line at $2\,M_\odot$. Solid and dashed contours enclose the NICER 68\% and 90\% credible regions, respectively, for PSR J0030+0451, J0437--4715, and J0740+6620 \cite{Riley2019_ApJ887-L21,Choudhury2024_ApJ971-L20,Riley2021_ApJ918-L27}. (d) Trace anomalies for the EOSs in (b). The dashed horizontal line marks $\Delta=0$. In (b) and (d), $\epsilon_0=150~{\rm MeV\,fm^{-3}}$.}
  \label{fig:representative}
\end{figure*}

The high-$\eta_V$ and high-$\eta_D$ models in Fig.~\ref{fig:representative} lie 0.64 and 1.26 log-score units below the MAP point, respectively. All three plotted stellar sequences reach masses above $2\,M_\odot$. The $R_{1.4}$ markers in panel (c) give 11.30 km (MAP), 11.69 km (high $\eta_V$), and 11.86 km (high $\eta_D$). In the original EOS tables the corresponding first zeros of $\Delta$ occur at 1777, 1619, and $1847~{\rm MeV\,fm^{-3}}$. The auxiliary constructions in panels (b) and (d) illustrate how the transition can affect $\Delta$ at lower energy density.

\begin{table*}[t]
  \centering
  \caption{Quantitative native-EOS checks for the two representative 2SC--CFL coexistence estimates used as auxiliary Maxwell constructions.  The transition values are obtained from the independently rerun phase tables. Here $\mu_{\rm tr}=\mu_{B,\rm tr}/3$ is the quark chemical potential.  At the common transition chemical potential the two phase pressures agree within the numerical tolerance of the native solver, and the quoted $\epsilon_L$ and $\epsilon_R$ are the corresponding low- and high-density endpoints.}
  \label{tab:coexistence}
  \begin{tabular}{lcccccc}
    \hline
    representative & $\eta_V$ & $\eta_D$ & $\mu_{B,\rm tr}$ (MeV) & $\mu_{\rm tr}$ (MeV) & $P_{\rm tr}$ (MeV fm$^{-3}$) & $(\epsilon_L,\epsilon_R)$ (MeV fm$^{-3}$) \\
    \hline
    MAP & 0.350 & 1.560 & 1208.8 & 402.9 & 115.0 & (540.6,648.1) \\
    high-$\eta_D$ & 0.225 & 1.660 & 1120.9 & 373.6 & 97.1 & (468.5,563.5) \\
    \hline
  \end{tabular}
\end{table*}

For the MAP and high-$\eta_D$ models, the 2SC and CFL pressures were matched at a common quark chemical potential (Table~\ref{tab:coexistence}). The resulting constant-pressure segments are used only in the auxiliary reconstructions. At the MAP point, $\epsilon=600~{\rm MeV\,fm^{-3}}$ lies between the plateau endpoints, 540.6 and $648.1~{\rm MeV\,fm^{-3}}$. Its pressure gives $\Delta_{600}=1/3-115.0/600=0.1417$, compared with 0.1011 on the original table. The shift of 0.0406 at this one point is comparable to the full width (0.0382) of the original grid's central 68\% interval. At the high-$\eta_D$ point the plateau ends at $563.5~{\rm MeV\,fm^{-3}}$, below the energy density used for $\Delta_{600}$.

The vector interaction contributes repulsive pressure, while diquark pairing affects the pressure through the competition between phases. Across the weighted grid, a regression on the two principal coordinates associates a displacement of one standard deviation along the fitted ridge direction with shifts of about $+0.008$ in $\Delta_{600}$, $+0.009$ in $\Delta_{\min}$, and $+24~{\rm MeV\,fm^{-3}}$ in the first-crossing density. To test the effect of phase selection at comparable stellar properties, a separate set of matched pairs was drawn from the original grid.

Each member of a pair was required to have normalized weight above $10^{-3}$. The two models were matched to within 0.1 km in $R_{1.4}$, 5\% of the larger value in $\Lambda_{1.4}$, and $0.05\,M_\odot$ in $M_{\max}$. Of the 43 matching pairs, the largest tabulated difference in $\Delta_{600}$ was 0.1173, for A $(0.2625,1.670)$ and B $(0.3000,1.660)$ in Table~\ref{tab:matchedcounterfactual}. For A, the interpolation at $600~{\rm MeV\,fm^{-3}}$ spans distinct solutions. Here $\mu_B$ decreases from 1206 to 1086 MeV as $\epsilon$ increases from 555 to $607~{\rm MeV\,fm^{-3}}$. For B, the CFL root search failed at the two chemical potentials bracketing the interpolation point.

The original phase solutions were tabulated in quark chemical potential $\mu=\mu_B/3$ from 0 to 700 MeV in 2 MeV steps. For the matched pair, both phases were continued at $T=1$ MeV, and their equal-pressure crossings were bracketed in quark chemical potential at 360.2--360.3 MeV (A) and 366.4--366.5 MeV (B). In the native energy convention, the Maxwell plateaus span 415.9--597.9 and 426.8--607.6 MeV\,fm$^{-3}$, respectively. At 600 MeV\,fm$^{-3}$, A lies on the CFL branch and B on its plateau. Their pressures are 77.75 and 81.24 MeV\,fm$^{-3}$. This gives $|\Delta_{600,A}-\Delta_{600,B}|=|81.24-77.75|/600\simeq0.0058$. Refining the crossing grid from 1 to 0.1 MeV changes the pressure difference by about 0.001 MeV\,fm$^{-3}$.

For the stellar calculation, the continued CFL solution was joined to the high-density branch of the original EOS table. The low-pressure branch and its reference offsets were retained, and the first pressure segment was extrapolated to the surface. The EOS was represented by piecewise-linear segments, and the tidal matching condition was imposed at both the phase boundary and the bare stellar surface. The calculation was repeated with the energy density reconstructed from $\epsilon=\Omega+Ts+\sum_i\mu_i n_i$, where $T$ is the temperature and $s$ is the entropy density. The sum includes the conserved charge and color terms. Each maximum mass obtained in the pressure coordinate was independently reproduced to within $2\times10^{-6}\,M_\odot$ by integrating in enthalpy on the same EOS segments. This checks the stellar integration at fixed EOS and surface normalization. The latter is examined independently below (Table~\ref{tab:surfaceaudit}). With this normalization, the pair still satisfies the relative matching criteria, but both reconstructed sequences fall below the absolute mass cut.

The branch check was extended to two further coordinates, $(\eta_V,\eta_D)=(0.30,1.65)$ and $(0.45,1.57)$. Both fall below the mass cut after reconstruction. At $(0.45,1.57)$ the 2SC and CFL pressures cross between $\mu_q=400$ and $402$ MeV at $T=1$ MeV. The native and thermodynamically reconstructed energy densities give $M_{\max}=1.875$ and $1.900\,M_\odot$, respectively. Together, the four excluded coordinates carry $2.6761\%$ of the total score weight on the original grid. After the weights of the remaining 549 grid coordinates are renormalized, the $\Delta_{600}$ median (0.09959) and central 68\% interval ($[0.07750,0.11569]$) are recovered at the quoted precision. The median energy density of the first $\Delta=0$ crossing also remains at $1776.6~{\rm MeV\,fm^{-3}}$, while its central 68\% interval shifts from $[1574.9,2028.7]$ to $[1593.2,2196.5]~{\rm MeV\,fm^{-3}}$. In this exclusion test, the original EOS tables and relative weights are retained for all 549 retained coordinates, including the MAP point. Propagating such shifts into a revised grid distribution would require recalculating stellar sequences and scores for the affected coordinates.

\begin{table*}[t]
  \centering
  \small
  \caption{Matched pair with the largest tabulated difference in $\Delta_{600}$. A and B denote $(\eta_V,\eta_D)=(0.2625,1.670)$ and $(0.3000,1.660)$, respectively. The original EOS tables and both Maxwell reconstructions use the same surface prescription. The two Maxwell rows use the native and Euler-reconstructed energy densities, respectively. The last column gives the absolute difference at $\epsilon=600~{\rm MeV\,fm^{-3}}$.}
  \label{tab:matchedcounterfactual}
  \begin{tabular}{lccccccc}
    \hline
    & \multicolumn{2}{c}{$R_{1.4}$ (km)} & \multicolumn{2}{c}{$\Lambda_{1.4}$}
    & \multicolumn{2}{c}{$M_{\max}/M_\odot$} & $|\Delta_{600,A}-\Delta_{600,B}|$ \\
    EOS construction & A & B & A & B & A & B & \\
    \hline
    Production tables          & 12.424 & 12.473 & 583.6 & 573.7 & 2.072 & 2.083 & 0.1173 \\
    Maxwell, native energy     & 12.532 & 12.511 & 580.7 & 570.1 & 1.874 & 1.892 & 0.0058 \\
    Maxwell, Euler energy      & 12.692 & 12.668 & 631.7 & 619.7 & 1.895 & 1.914 & 0.0058 \\
    \hline
  \end{tabular}
\end{table*}

\subsection{Relation among trace anomaly, pressure, and sound speed}

\begin{figure*}[t]
  \centering
  \includegraphics[width=0.98\textwidth]{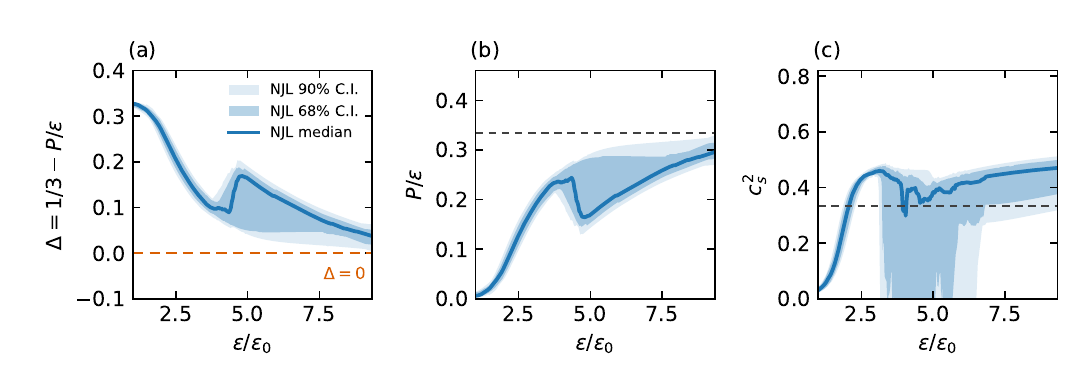}
  \caption{
  Pointwise diagnostics for the reference RG-NJL grid with the selections of Sec.~\ref{sec:surface_selection}. The panels show (a) the normalized trace anomaly $\Delta$, (b) the pressure ratio $P/\epsilon$, and (c) the squared sound speed $c_s^2=dP/d\epsilon$. Energy density is given in units of $\epsilon_0=150~{\rm MeV\,fm^{-3}}$. Solid blue curves give the medians, and the dark and light bands enclose the central 68\% and 90\% of the score weight among EOSs tabulated at each density. The dashed lines mark $\Delta=0$ in (a) and the conformal value $1/3$ in (b) and (c). Panel (c) displays only the nonnegative range of the tabulated derivatives.}
  \label{fig:observables}
\end{figure*}

Panels (a) and (b) of Fig.~\ref{fig:observables} are related point by point by $P/\epsilon=1/3-\Delta$. The lower edge of each central interval in $\Delta$ therefore maps to the upper edge of the corresponding interval in $P/\epsilon$. Over the benchmark range $150$--$900~{\rm MeV\,fm^{-3}}$, the median pressure ratio stays below $1/3$ even where the median squared sound speed in panel (c) exceeds $1/3$. On a smooth EOS segment, the sign of $d\Delta/d\epsilon$ is set by the difference between $P/\epsilon$ and $c_s^2$ [Eq.~\eqref{eq:delta_slope}]. For example, if $c_s^2>P/\epsilon$ while $P/\epsilon<1/3$, the trace anomaly is positive and decreasing.

Care is needed near changes of branch. At $\epsilon\simeq602~{\rm MeV\,fm^{-3}}$, the 16th percentile of the tabulated $dP/d\epsilon$ is approximately $-0.20$, below the lower axis limit in panel (c). A band reaching the axis therefore does not establish a common constant-pressure plateau. The reference grid retains the tabulated phase assignments, and finite differences across unresolved switches cannot be interpreted as sound speeds of a stable homogeneous phase. The illustrative Maxwell constructions are examined separately in Fig.~\ref{fig:representative}.

The slope was evaluated for each of the 5000 score-weighted draws in the tabulated band sample. At $\epsilon\simeq301$, 602, and $898~{\rm MeV\,fm^{-3}}$, the median values obtained from $(P/\epsilon-c_s^2)/\epsilon$ are $-8.20$, $-1.82$, and $-2.35$, respectively, in units of $10^{-4}~({\rm MeV\,fm^{-3}})^{-1}$. The corresponding central 68\% intervals are $[-9.16,-6.64]$, $[-3.54,7.34]$, and $[-2.60,0.11]$ in the same units. Centered differences of the tabulated $\Delta(\epsilon)$ curves give medians of $-8.20$, $-2.88$, and $-2.42$. The two evaluations agree most closely at the lowest density and differ most at the intermediate point. The rise of the median $\Delta$ between 600 and $720~{\rm MeV\,fm^{-3}}$ in Fig.~\ref{fig:benchmark} is a change between pointwise quantiles. The local slopes quoted here are obtained by differentiating individual EOSs before taking their quantiles.

Sensitivity of $\Delta(\epsilon)$ to pairing, high-density matching, and phase transitions has also been studied in other quark-matter models \cite{Jimenez2019_PRD100-114041,Ivanytskyi2022_Particles5-514,Oikonomou:2023otn,Fukushima2025_PRD111-094006,Jimenez2024_PRD110-114014}. In Pinto's NJL-to-pQCD construction, a positive $\Delta$ can coexist with $c_s^2>1/3$ when the vector coupling varies with chemical potential \cite{Pinto2023_PRC107-045807}. In the present calculation both coupling ratios are fixed along each EOS, while the mean fields, pairing gaps, and favored phase can change with density.

\subsection{Robustness of the vector–diquark correlation}

\begin{figure*}[t]
  \centering
  \includegraphics[width=0.96\textwidth]{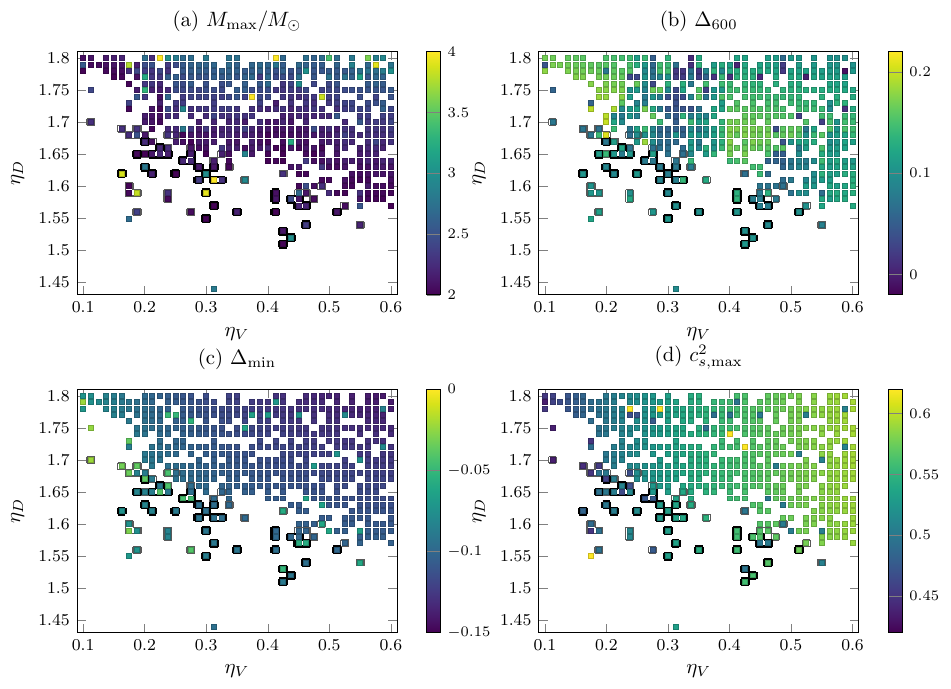}
  \caption{Stellar and EOS properties at the 553 coupling pairs in the final grid table. Colors give (a) the maximum stellar mass, (b) the normalized trace anomaly at $600~{\rm MeV\,fm^{-3}}$, (c) the minimum trace anomaly, and (d) the maximum tabulated $dP/d\epsilon$ along each EOS. The same weight boundaries are shown in all four panels. In descending order of reference grid weight, the first 35 cells carry 68.37\% of the total (thick black outlines) and the first 65 carry 90.05\% (thin gray outlines). Blank cells have no entry in the final table. The upper color limits in (a) and (d) are $4\,M_\odot$ and 0.62, respectively. Values above those limits are shown in the endpoint color.}
  \label{fig:mechanism}
\end{figure*}

In Fig.~\ref{fig:mechanism} the outlined cells trace the negative correlation between $\eta_V$ and $\eta_D$ found in Fig.~\ref{fig:corner}. Here the individual grid cells are shown without smoothing, revealing disconnected groups. The colors represent the value of each observable at fixed couplings. In particular, several cells with large $M_{\max}$ carry little weight under the combined radius, tidal, and surface constraints. In panel (d), a maximum is taken over the entire tabulated EOS, including unresolved branch switches. Five cells have $c_{s,\max}^2>1$ and together carry 0.22\% of the total weight. These extrema require a branch-resolved derivative for a physical interpretation.

Across the 485 positive-weight cells the weighted Pearson correlations of the first-crossing density $\epsilon_{\Delta=0}$ with $\eta_V$, $\eta_D$, and $M_{\max}$ are $-0.711$, $+0.420$, and $+0.005$, respectively. Within the selected models, an earlier first crossing tends to accompany a larger vector coupling, while the linear association with maximum mass is weak.

Table~\ref{tab:robustness} compares sensitivity runs performed before the final 553-coordinate weight table was assembled. With the shifted surface prescription, changing the low-density cutoff from $10^{-5}$ to $10^{-2}~{\rm fm^{-3}}$ gives correlations between $-0.70$ and $-0.67$, median $\Delta_{600}$ values of 0.093--0.101, and median first-crossing densities of 1775--$1862~{\rm MeV\,fm^{-3}}$. At fixed cutoff the three mass--radius scores give the same marginal coupling medians at the quoted precision. The upper tail of the first-crossing distribution is more sensitive. Its 84th percentile rises from about $2028~{\rm MeV\,fm^{-3}}$ for the geometric mean to about $2174$ and $2177~{\rm MeV\,fm^{-3}}$ for the profile and marginalized scores, respectively.

When the surface prescription was varied, 565 cells were accepted with the shifted proxy and 568 with $\mu_B(P=0)<930~{\rm MeV}$, with 561 in common. The coupling correlation changes from $-0.70$ to $-0.57$, while the medians of $R_{1.4}$ and $\Delta_{600}$ change from 11.77 to 11.71 km and from 0.100 to 0.101, respectively. For normalized weights $w_j$, the effective sample size $1/\sum_j w_j^2$ is 57.5 on the final shifted-proxy grid and was 55.0 in the thermodynamic cross-check. For the latter selection, the central 68\% marginal intervals are $[0.2125,0.4375]$ for $\eta_V$ and $[1.534,1.650]$ for $\eta_D$. Their widths are 45\% and 32\% of the respective full prior widths on the refined grid.

Resolution was tested separately under the thermodynamic surface condition using interlaced subgrids of tabulated EOSs. From coarse to fine, the weighted correlations were $-0.76$, $-0.60$, and $-0.57$, and the regression slopes of $\eta_D$ on $\eta_V$ were $-0.24$, $-0.27$, and $-0.29$. The ratio of the dispersions along the two principal axes fell from 5.2 to 3.0 and then 2.6. Across these resolutions the marginal medians spanned 0.2625--0.300 for $\eta_V$, 1.58--1.63 for $\eta_D$, 0.099--0.102 for $\Delta_{600}$, and $(1.76$--$1.87)\times10^3~{\rm MeV\,fm^{-3}}$ for $\epsilon_{\Delta=0}$. The negative correlation is recovered at each resolution, although the inferred ridge width varies. The effect of the 19 missing scores on the inferred ridge width could not be quantified.

\begin{table*}[t]
  \centering
  \caption{Sensitivity to the surface and mass--radius prescriptions. $N_{\rm final}$ counts the grid cells accepted in each sensitivity test. The reference distribution in Fig.~\ref{fig:mechanism} is evaluated from a separate table of 553 coupling pairs. The first block varies $n_B^{\rm min}$ (in fm$^{-3}$) at fixed geometric-mean score. The second compares scores at $n_B^{\rm min}=10^{-4}~{\rm fm^{-3}}$. The final row uses the independent thermodynamic surface selection. MAP denotes the highest-score grid point. Asymmetric offsets give the 16th and 84th percentiles relative to the median. The first-crossing energy density is in MeV\,fm$^{-3}$.}
  \label{tab:robustness}
  \begin{tabular}{lccccccc}
    \hline
    case & $N_{\rm final}$ & MAP $(\eta_V,\eta_D)$ & median $(\eta_V,\eta_D)$ & $\rho_{\eta_V\eta_D}$ & $R_{1.4}$ (km) & $\Delta_{600}$ & $\epsilon(\Delta=0)$ \\
    \hline
    $n_B^{\rm min}=10^{-5}$ & 410 & $(0.425,1.53)$ & $(0.288,1.62)$ & $-0.69$ & $11.77^{+0.46}_{-0.58}$ & $0.093^{+0.020}_{-0.018}$ & $1794^{+451}_{-200}$ \\
    $n_B^{\rm min}=10^{-4}$ & 565 & $(0.350,1.56)$ & $(0.300,1.61)$ & $-0.70$ & $11.77^{+0.46}_{-0.54}$ & $0.100^{+0.016}_{-0.022}$ & $1775^{+253}_{-201}$ \\
    $n_B^{\rm min}=10^{-3}$ & 672 & $(0.350,1.56)$ & $(0.313,1.60)$ & $-0.67$ & $11.67^{+0.56}_{-0.49}$ & $0.101^{+0.032}_{-0.022}$ & $1776^{+408}_{-202}$ \\
    $n_B^{\rm min}=10^{-2}$ & 622 & $(0.350,1.56)$ & $(0.275,1.61)$ & $-0.69$ & $11.65^{+0.53}_{-0.64}$ & $0.099^{+0.016}_{-0.021}$ & $1862^{+430}_{-204}$ \\
    \hline
    geometric mean & 565 & $(0.350,1.56)$ & $(0.300,1.61)$ & $-0.70$ & $11.77^{+0.46}_{-0.54}$ & $0.100^{+0.016}_{-0.022}$ & $1775^{+253}_{-201}$ \\
    profile & 565 & $(0.4375,1.52)$ & $(0.300,1.61)$ & $-0.66$ & $11.76^{+0.55}_{-0.56}$ & $0.100^{+0.016}_{-0.022}$ & $1774^{+400}_{-201}$ \\
    marginalized & 565 & $(0.350,1.56)$ & $(0.300,1.61)$ & $-0.69$ & $11.77^{+0.50}_{-0.56}$ & $0.100^{+0.016}_{-0.022}$ & $1774^{+403}_{-201}$ \\
    \hline
    $\mu_B(P=0)<930~{\rm MeV}$ & 568 & $(0.2625,1.52)$ & $(0.300,1.60)$ & $-0.57$ & $11.71^{+0.50}_{-0.61}$ & $0.101^{+0.020}_{-0.023}$ & $1787^{+319}_{-194}$ \\
    \hline
  \end{tabular}
\end{table*}

\subsection{Sensitivity to the RG prescription and checks on the selected branches}
\label{sec:rgcontrol}

At each of the three representative coupling pairs in Fig.~\ref{fig:representative}, the calculation was repeated with RG consistency switched off. The candidate phases, phase-selection rule, chemical-potential mesh, stellar solver, multimessenger score, and surface prescription were held fixed. The phase was selected independently in each run. The comparison therefore includes the change in the favored phase induced by the RG switch.

At the MAP and high-$\eta_D$ points, the RG-on solutions at $\mu_q=600~{\rm MeV}$ are CFL, with three nonzero gaps. In both RG-off runs, 2SC is selected and only $\Delta_3$ is nonzero (Table~\ref{tab:rgcontrol}). At the MAP point $R_{1.4}$ increases from 11.29 to 14.36 km and $\Lambda_{1.4}$ from 365 to 652. At high $\eta_D$ the corresponding changes are from 11.87 to 15.89 km and from 525 to 1000. The trace anomaly at fixed energy density, $\Delta_{600}$, decreases by 0.044 and 0.103, respectively, and its first zero moves to lower energy density by 387 and $449~{\rm MeV\,fm^{-3}}$. These shifts compare the selected EOSs at the two tabulated points.

\begin{table*}[t]
  \centering
  \scriptsize
  \caption{EOS and stellar properties in paired RG-on and RG-off runs. The branch and gaps are evaluated at quark chemical potential $\mu_q=\mu_B/3=600~{\rm MeV}$. The normalized trace anomaly $\Delta_{600}$ is evaluated at energy density $\epsilon=600~{\rm MeV\,fm^{-3}}$. All stellar quantities are computed with the reference surface prescription.}
  \label{tab:rgcontrol}
  \begin{tabular}{lcccc}
    \hline
    quantity & MAP RG-on & MAP RG-off & high-$\eta_D$ RG-on & high-$\eta_D$ RG-off \\
    \hline
    $(\eta_V,\eta_D)$ & $(0.35,1.56)$ & $(0.35,1.56)$ & $(0.225,1.66)$ & $(0.225,1.66)$ \\
    branch at $\mu_q=600~{\rm MeV}$ & CFL & 2SC & CFL & 2SC \\
    $(\Delta_1,\Delta_2,\Delta_3)$ (MeV) & $(195,195,201)$ & $(0,0,288)$ & $(205,205,210)$ & $(0,0,308)$ \\
    $M_{\max}/M_\odot$ & 2.18 & 2.29 & 2.22 & 2.49 \\
    $R_{1.4}$ (km) & 11.29 & 14.36 & 11.87 & 15.89 \\
    $\Lambda_{1.4}$ & 365 & 652 & 525 & 1000 \\
    $\Delta_{600}$ & 0.101 & 0.057 & 0.122 & 0.019 \\
    $\epsilon(\Delta=0)$ (MeV fm$^{-3}$) & 1777 & 1390 & 1847 & 1398 \\
    \hline
  \end{tabular}
\end{table*}

Log scores are available for all three pairs of runs (Table~\ref{tab:rgaudit}). Switching off RG consistency lowers $\ln{\cal L}$ by 14.06 at the MAP point, 134.78 at high $\eta_D$, and 43.63 at high $\eta_V$. These are pointwise differences under the score defined in Eq.~\eqref{eq:posterior}. A comparison of model evidences would require a likelihood and integration over the parameter space of each model.

\begin{table*}[t]
  \centering
  \scriptsize
  \caption{Multimessenger log scores for the three paired runs. The last column gives $\Delta\ln{\cal L}=\ln{\cal L}_{\rm off}-\ln{\cal L}_{\rm on}$ at fixed couplings.}
  \label{tab:rgaudit}
  \begin{tabular}{lccc}
    \hline
    ridge point & RG-on $\ln{\cal L}$ & RG-off $\ln{\cal L}$ & $\Delta\ln{\cal L}$ \\
    \hline
    MAP $(0.35,1.56)$ & $-13.4453$ & $-27.5018$ & $-14.0565$ \\
    high-$\eta_D$ $(0.225,1.66)$ & $-14.7043$ & $-149.4887$ & $-134.7844$ \\
    high-$\eta_V$ $(0.4625,1.54)$ & $-14.2966$ & $-57.9268$ & $-43.6302$ \\
    \hline
  \end{tabular}
\end{table*}

A separate branch check was performed at $(\eta_V,\eta_D)=(0.325,1.58)$, where the stellar structure calculation had failed. Two stationary 2SC solutions were followed independently. Their thermodynamic potentials $\Omega$ exchange order between $\mu_q=302.19921875$ and $302.2001953125~{\rm MeV}$, with a linearly interpolated crossing near $302.20005~{\rm MeV}$. At both endpoints the charge and color residuals were small and the gap residuals were of order $10^{-12}$. This bracket establishes the relative ordering of these two roots only. A globally favored phase and a viable stellar sequence at this point remain undetermined.

The RG-on surface prescription was checked at the three representative points in Table~\ref{tab:surfaceaudit}. The extrapolated proxy lies below $\mu_B(P=0)$ by 8.64 MeV at the MAP point, 1.49 MeV at high $\eta_V$, and 5.63 MeV at high $\eta_D$. Both quantities fall below 930 MeV in all three cases. The independent grid selection based on $\mu_B(P=0)$ is reported in Table~\ref{tab:robustness}.

\begin{table}[t]
  \centering
  \small
  \caption{Zero-pressure quantities extrapolated on the shifted, finite-density RG-on branches. The proxy is $\epsilon(P=0)/n_B(P=0)$, evaluated before rounding the table entries. All three raw low-density extrapolations yield nonpositive $n_B(P=0)$. Energy per baryon and baryon chemical potential are given in MeV, baryon density in fm$^{-3}$, and energy density in MeV fm$^{-3}$. The factor $10^3$ in the density row is for display.}
  \label{tab:surfaceaudit}
  \begin{tabular}{lccc}
    \hline
    quantity & MAP & high-$\eta_V$ & high-$\eta_D$ \\
    \hline
    $(\eta_V,\eta_D)$ & $(0.35,1.56)$ & $(0.4625,1.54)$ & $(0.225,1.66)$ \\
    $\mu_B(P=0)$ & 905.04 & 911.78 & 845.48 \\
    $10^3 n_B(P=0)$ & 0.757 & 0.157 & 0.376 \\
    $\epsilon(P=0)$ & 0.679 & 0.143 & 0.316 \\
    shifted proxy & 896.40 & 910.29 & 839.85 \\
    proxy$-\mu_B(P=0)$ & $-8.64$ & $-1.49$ & $-5.63$ \\
    \hline
  \end{tabular}
\end{table}

At fixed $n_B$ and $\mu_B$, subtracting the reference values $\epsilon_r$ and $P_r$ shifts the cold-limit residual $\epsilon+P-\mu_B n_B$ by $-(\epsilon_r+P_r)$. In a separate MAP run the shifted residuals were 6.71 and $16.91~{\rm MeV\,fm^{-3}}$ at $\mu_B=972$ and 1254 MeV, respectively, and below $10^{-3}~{\rm MeV\,fm^{-3}}$ in magnitude at 1278 MeV. At the first two points the raw and shifted residuals agreed within $0.001~{\rm MeV\,fm^{-3}}$. The run was performed at $T=1~{\rm MeV}$. For neutral matter in equilibrium at finite temperature, $\epsilon+P=Ts+\mu_B n_B$. The residual $\epsilon+P-\mu_B n_B-Ts$ evaluated on the raw table was 6.70 and $16.89~{\rm MeV\,fm^{-3}}$ at $\mu_B=972$ and 1254 MeV, respectively. These residuals therefore persist after both the reference shift and the finite-temperature contribution have been accounted for. On the smooth segments at 972 and 1278 MeV, centered differences over $\mu_B\pm6~{\rm MeV}$ gave $dP/d\mu_B-n_B=-8.8\times10^{-5}$ and $2.6\times10^{-6}~{\rm fm^{-3}}$, respectively. The derivative was evaluated only on smooth segments. The zero-pressure proxy in Sec.~\ref{sec:surface_selection} is used for branch selection. The checks above leave its full thermodynamic consistency unresolved.

\subsection{Compact-star predictions and microscopic interpretation}

\begin{figure*}[t]
  \centering
  \includegraphics[width=0.92\textwidth]{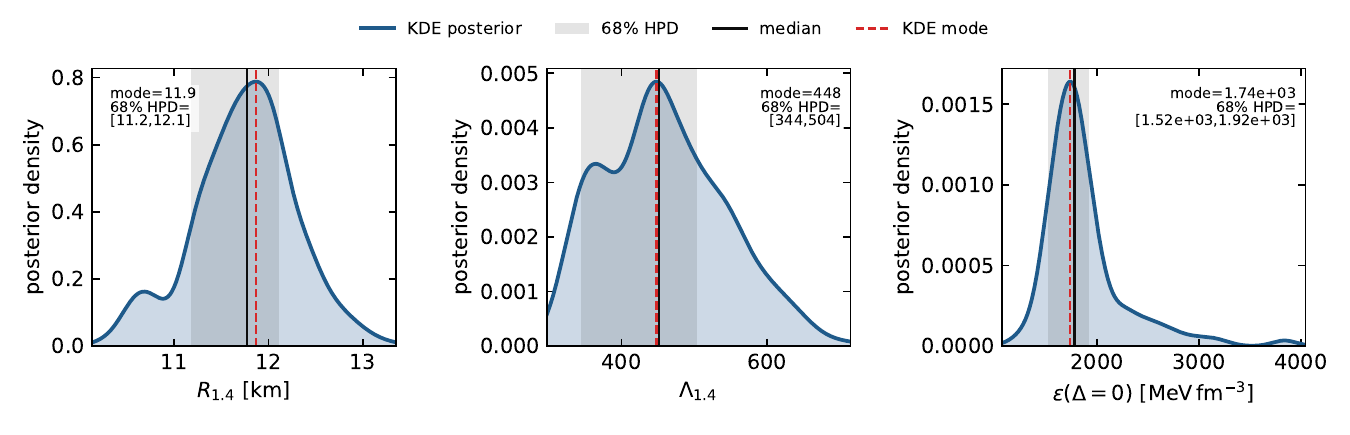}
  \caption{
  Score-weighted distributions of $R_{1.4}$, $\Lambda_{1.4}$, and the energy density $\epsilon_{\Delta=0}$ at the first zero of $\Delta$ along each tabulated EOS. Blue curves show kernel density estimates, gray shading indicates the 68\% highest-density intervals, and red dashed lines mark the modes of the smoothed distributions. Black vertical lines mark the medians. Equal-tailed intervals computed directly from the grid weights are given in Table~\ref{tab:gridquantiles}.}
  \label{fig:predictions}
\end{figure*}

For a bare $1.4\,M_\odot$ star, the score-weighted median radius is 11.77 km and the median tidal deformability is 451 (Fig.~\ref{fig:predictions}). The corresponding central 68\% intervals are $[11.28,12.23]$ km and $[365,547]$ (Table~\ref{tab:gridquantiles}). These values were obtained with the NICER and GW170817 scores, the requirement $M_{\max}>2\,M_\odot$, and the reference surface prescription of Sec.~\ref{sec:surface_selection}. Under these selections, the median maximum mass is $2.18\,M_\odot$.
The third panel of Fig.~\ref{fig:predictions} refers to the EOS over its full tabulated energy-density range. A first zero was found for all 485 EOSs with positive weight. The median crossing occurs at $1777~{\rm MeV\,fm^{-3}}$, well above the upper end of the $150$--$900~{\rm MeV\,fm^{-3}}$ comparison range. Whether this density is reached inside a stable star depends on the central energy density of the corresponding stellar sequence.

\begin{table*}[t]
  \centering
  \small
\caption{Score-weighted quantiles on the locally refined grid with the original phase assignments and the reference mass and surface selections. For each quantity, the values are sorted in ascending order and the first value at which the cumulative normalized weight reaches the indicated percentile is reported.}
  \label{tab:gridquantiles}
  \begin{tabular}{lccc}
    \hline
    quantity & 16th percentile & median & 84th percentile \\
    \hline
    $\eta_V$ & 0.2125 & 0.3000 & 0.4375 \\
    $\eta_D$ & 1.55 & 1.61 & 1.65 \\
    $\Delta_{600}$ & 0.0775 & 0.0996 & 0.1157 \\
    $R_{1.4}$ (km) & 11.28 & 11.77 & 12.23 \\
    $\Lambda_{1.4}$ & 365 & 451 & 547 \\
    $M_{\max}$ ($M_\odot$) & 2.05 & 2.18 & 2.68 \\
    $\epsilon_{\Delta=0}$ (MeV\,fm$^{-3}$) & 1575 & 1777 & 2029 \\
    \hline
  \end{tabular}
\end{table*}

\begin{figure*}[t]
  \centering
  \includegraphics[width=0.98\textwidth]{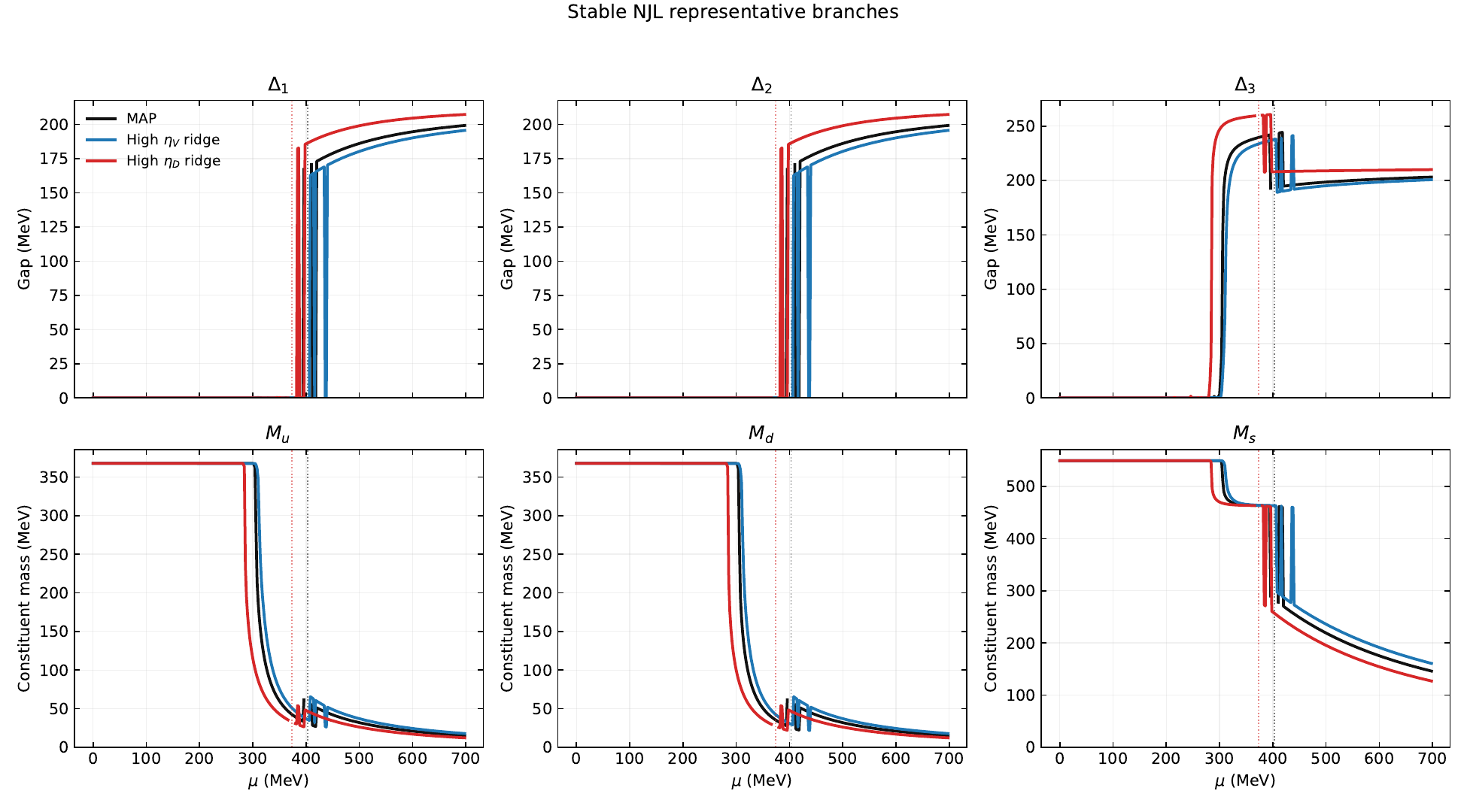}
  \caption{
  Diquark gaps $\Delta_1$, $\Delta_2$, and $\Delta_3$ (upper panels) and constituent masses $M_u$, $M_d$, and $M_s$ (lower panels) as functions of the quark chemical potential $\mu=\mu_B/3$. At each sampled $\mu$, the solution with the lowest $\Omega$ among the converged branches is shown for the three coupling pairs in Fig.~\ref{fig:representative}. The dotted vertical lines mark the auxiliary 2SC--CFL coexistence estimates for the MAP point (black, 402.9 MeV) and the high-$\eta_D$ point (red, 373.6 MeV) from Table~\ref{tab:coexistence}. The crossing for the high-$\eta_V$ point (blue) remains unresolved.}
  \label{fig:microphysics}
\end{figure*}

At low $\mu$, all three gaps are negligible and the constituent masses are close to their vacuum values (Fig.~\ref{fig:microphysics}). As $\mu$ increases, $M_u$ and $M_d$ decrease and $\Delta_3$ develops while $\Delta_1$ and $\Delta_2$ are still negligible, as expected for 2SC matter. At higher $\mu$, all three gaps are finite and $M_s$ decreases substantially. For the MAP and high-$\eta_D$ points, the pressures of the competing phases were matched separately to locate the transitions used in Fig.~\ref{fig:representative}.

The stellar predictions are conditional on the bare RG-NJL sequences with a finite-density, zero-pressure surface. The Li/Fujimoto bands and heavy-ion measurements serve as external benchmarks. Other compact-star studies have considered CFL configurations motivated by HESS J1731--347 or GW190814, hybrid stars with hadron--quark matching, and density-dependent quark-mass models \cite{Oikonomou:2023otn,Albino2024PRD110083037,Issifu2024_strongQM}. The microscopic comparison here concerns the low-temperature 2SC--CFL transition at selected coupling pairs. A broader phase diagram can include $u$SC and $d$SC phases and a doubly critical point \cite{Gholami2026_DoublyCritical}. A self-consistent treatment of mixed phases remains an extension of the present calculation.

\section{Conclusions}
\label{sec:conclusion}
In summary, the influence of competing color-superconducting phases on the trace anomaly of bare quark stars was examined within the RG-consistent NJL model. Models with different vector and diquark couplings were weighted using multimessenger observations and compared at similar radii, tidal deformabilities, and maximum masses.
Among the 43 matched pairs, the largest tabulated difference in $\Delta_{600}$ was 0.1173. When the 2SC--CFL transition was reconstructed for this pair, the difference was reduced to 0.0058 and both maximum masses fell below $2\,M_\odot$ (Table~\ref{tab:matchedcounterfactual}).

Under the specified bare-branch prescription, an anti-correlated vector--diquark ridge is selected by the compact-star score with median couplings $(0.30,1.61)$. The median $\Delta$ stays positive over $150$--$900~{\rm MeV\,fm^{-3}}$, and the median first crossing along the EOS tables lies near $1.78\times10^3~{\rm MeV\,fm^{-3}}$. Excluding all four coordinates that fail the mass cut after branch reconstruction preserves the direct-grid median and central 68\% interval of $\Delta_{600}$, while raising the 84th percentile of the first-crossing energy density from 2029 to $2197~{\rm MeV\,fm^{-3}}$. The other coordinates retain their original phase assignments. The median overlaps the Fujimoto reconstruction at intermediate energy density and exceeds its upper edge toward the high-density end of the comparison window.

The RG-switch reruns measure pointwise sensitivity that includes phase re-selection. The MAP coexistence example also shows that treating a transition differently can change $\Delta_{600}$ by about 0.04 at fixed couplings. Both effects limit the microscopic interpretation of the weighted band.
The intervals describe normalized weights under the specified grid prior, score, mass cut, and surface prescription. Their physical interpretation requires a consistent thermodynamic normalization and reliable phase selection across the weighted support. These stellar data constrain the model sequences without determining the composition of an observed star.

\section*{Acknowledge}
We thank Prof. Bao-An Li for fruitful discussions. This work was supported by the Fundamental Research Program of Shanxi Province (Grant No. 202603021210365).

\bibliography{strange_quark,trace_refs_add}

\end{document}